\documentclass[conference]{IEEEtran}
\usepackage[T1]{fontenc}
\usepackage[utf8]{inputenc}
\usepackage{amsmath,amssymb,booktabs,graphicx,cite}
\usepackage{url}
\title{Mnemotif: Theme-Centric Cognitive Augmentation for Agentic Melody Development in DAWs}
\author{%
  \IEEEauthorblockN{Youwei Feng}
  \IEEEauthorblockA{Zhejiang University\\
  Hangzhou, China\\
  22421370@zju.edu.cn}
  \and
  \IEEEauthorblockN{Haoxuan Liu}
  \IEEEauthorblockA{Zhejiang University\\
  Hangzhou, China\\
  liuhaoxuan@zju.edu.cn}
}
\IEEEoverridecommandlockouts
\IEEEaftertitletext{%
  \vspace{-0.5\baselineskip}%
  \noindent\parbox{\textwidth}{\footnotesize
    This work has been submitted to the IEEE for possible publication.\\
    Copyright may be transferred without notice, after which this version may no longer be accessible.}\par
  \vspace{0.5\baselineskip}%
}
\begin{document}
\maketitle
\begin{abstract}
In human--agent cooperative music production, delegated lead-melody development requires creative judgment beyond edit execution. Mnemotif implements theme-centric cognitive augmentation (TCCA) in REAPER, separating cognitive evidence from execution. Creative Reflection organizes evidence from piece-specific thematic memory and contextual musical expectation around a shared melodic candidate, supporting reuse, variation, and contrast while preserving agent autonomy. Across 45 runs (five configurations, nine song--task pairs), both dual-resource configurations exhibited higher mean thematic coverage than the baseline and either single-resource configuration. Compared with independent access, integrated reflection retained substantial coverage and exhibited a higher variant share. Mean absolute changes in musical surprise between adjacent bars were also smaller. Trace and final-event evidence illustrate reflection-informed revision. In blind comparisons, 20 listeners favored full TCCA over the execution-capable baseline in 72.2\% of overall and 76.7\% of thematic-development choices. These findings support cognitive resource complementarity and candidate-centered evidence organization as design principles for cooperative creative work.
\end{abstract}
\begin{IEEEkeywords}
Cognitive augmentation, human--agent collaboration, thematic memory, musical expectation, digital audio workstations
\end{IEEEkeywords}

\section{Introduction}
Human--agent cooperative music production requires creative judgment in shared digital audio workstations (DAWs). Language-model agents execute delegated edits through specialized tools \cite{yu2023,elkins2025,doh2026}, but melody development also requires judging which established ideas to retain, vary, or contrast \cite{hu2026atelier}.

Thematic development and musical expectation provide complementary cognitive perspectives \cite{rohrmeier2022}. The former concerns the identity and transformation of musical ideas \cite{dai2024,bhandari2025,he2025}; the latter characterizes event predictability given stylistic and sequential regularities \cite{pearce2012,pearce2018}. Variations can preserve thematic identity while introducing unexpected events.

Cognitive augmentation extends tool-enabled execution with queryable evidence from computational models of musical cognition \cite{ebouky2025,pearce2007,agres2016}. Resource availability and evidence organization are distinct design dimensions for creative judgment.

Mnemotif implements theme-centric cognitive augmentation (TCCA) for bounded delegation in REAPER~\cite{reaper}. Creative Reflection organizes motif and phrase relations from thematic memory of preceding material and contextual event predictions around a shared candidate. Agents retain authority over creative decisions.

The study compares five configurations across completion, revision, and development. RQ1 examines evidence use in creative decisions. RQ2 examines how cognitive resources and their organization relate to thematic and predictive characteristics. RQ3 examines overall and thematic-development listener preferences for full TCCA versus the execution-capable baseline.

\section{Related Work}
\subsection{From Music Tool Use to Creative Decision Support}
Music-agent research spans execution support and creative decision support. MusicAgent routes tasks to music tools \cite{yu2023}, DAWZY enables reversible REAPER edits \cite{elkins2025}, and LLM2Fx-Tools plans effect chains \cite{doh2026}. Beyond tool use, ChatMusician trains language models on symbolic music \cite{yuan2024}, and Music Atelier examines failures to realize musical ideas \cite{hu2026atelier}. Libretto combines a symbolic grammar and corpus-calibrated structural metrics for gated refinement \cite{xu2026}. Building on cognitive-tool research \cite{ebouky2025}, TCCA focuses on which cognitive resources support delegated creative judgment and how their evidence is organized.

\subsection{Thematic Structure and Motivic Development}
Research on musical themes provides a basis for representing reuse and transformation. Theme Transformer conditions generation on recurring material \cite{shih2022}; Yin-Yang develops motifs through phrase generation, refinement, and selection \cite{bhandari2025}, and TOMI organizes reusable concepts and transformations \cite{he2025}. Pattern discovery identifies relationships among recurring musical materials \cite{meredith2002}; hierarchical repetition relates to melody, harmony, rhythm, and predictivity \cite{dai2024}. TCCA turns motif and phrase relations into a queryable, piece-specific cognitive resource.

\subsection{Musical Expectation and Creative Reflection}
Musical expectation complements thematic identity with predictive evidence. Multiple-viewpoint models \cite{conklin1995} and statistical learning \cite{pearce2018} characterize expectation. Surprise and uncertainty are distinct measures \cite{pearce2012,hansen2014} whose relation to pleasure depends on context \cite{gold2019,cheung2019}. Information dynamics help characterize musical grouping and form \cite{pearce2010group,tsai2024}. Computational composition \cite{pearce2007} and the distinction between internal reflection and external evaluation \cite{agres2016} motivate evidence-informed reflection and independent evaluation. TCCA organizes thematic and predictive evidence around a common candidate while retaining agent control over its selection.

\section{Theme-Centric Cognitive Augmentation Framework}
\subsection{Cooperative Delegation and Cognitive Augmentation}
\begin{figure}[!t]
\centering
\includegraphics[width=\columnwidth]{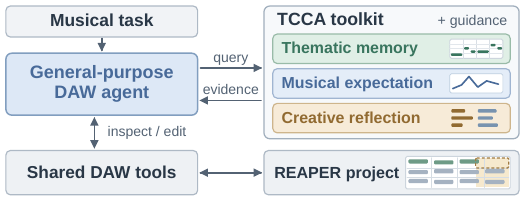}
\caption{TCCA separates musical evidence queries from DAW execution, enabling the agent to interleave analysis, candidate construction, and project editing.}
\label{fig:framework}
\end{figure}

TCCA supports delegated creative work through shared musical context, bounded editing responsibility, and agent-directed judgment. It separates cognitive evidence queries from project-editing operations within the shared DAW project (Fig.~\ref{fig:framework}).

The task formulation makes cognitive configuration a design variable within this cooperative setting. Let $\mathcal P$ be the multitrack project, $g$ the musical goal, $L$ the designated lead track, and $R=[a,b]$ the inclusive target range from bar $a$ to bar $b$. For a general-purpose DAW agent $\mathcal A$, configuration $q=(\mathcal T_q,\mathcal G_q)$ specifies tools and resources $\mathcal T_q$ and guidance $\mathcal G_q$. The edited project $\mathcal P'_q$ is
\begin{equation}
\mathcal P'_q=\mathcal A(\mathcal P,g,L,R;q).
\end{equation}
Across configurations, execution tools $\mathcal T$ are shared (Section~\ref{sec:conditions}); $q$ varies cognitive resources, query organization, and guidance. The edit contract requires preservation of content outside the target melody region.

\subsection{Complementary Cognitive Resources}\label{sec:theme-memory}
TCCA provides complementary evidence about thematic identity and contextual predictability. Thematic memory grounds a candidate in established musical ideas within the piece, whereas musical expectation contextualizes its events through learned sequential regularities.

\begin{figure}[!t]
\centering
\includegraphics[width=\columnwidth]{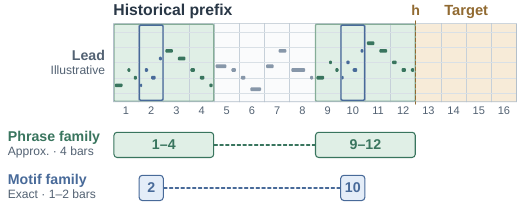}
\caption{Dual-granularity thematic memory. Phrase and motif relations form queryable, provisional families within the historical prefix; $h$ marks the first bar excluded from history.}
\label{fig:themes}
\end{figure}

\emph{Piece-specific thematic memory:} Memory makes earlier musical ideas queryable through motif- and phrase-level relations (Fig.~\ref{fig:themes}). The initial index uses lead notes beginning before the target start bar $a$; revision also retains access to the existing target. A historical cutoff $h\leq a$ denotes the first bar excluded from history. Exact short-motif matching identifies recurring local patterns, while approximate four-bar phrase matching captures broader transformations.

Both procedures are transposition-invariant and compare windows starting at least four bars apart. Phrase discovery samples four-bar windows every two bars and averages onset, pitch-interval, and contour similarities (threshold 0.75). Onsets match greedily one-to-one within 0.17 quarter-note beats. Interval (clipped to $\pm24$ semitones) and contour (interval sign) sequences use SequenceMatcher. Onset and sequence scores divide twice the matched count by the combined note count or sequence length, respectively. Exact one- and two-bar motif signatures comprise bar lengths, relative onset ticks, and successive pitch intervals. Motif eligibility filters exclude sparse patterns, simultaneous onsets, and simple stepwise runs.

A provisional graph groups relations into queryable families, prioritizing exact motifs and then higher-scoring phrases while respecting overlap exclusions, rejected pairs, and manual assignments. Families expose occurrence histories, return intervals, and motif--phrase containment. Agents may inspect or confirm relations and compare candidates without storing them.

\emph{Contextual musical expectation:} Prediction provides event-level surprise and predictive uncertainty as complementary evidence. IDyOMpy \cite{marion2025} uses a frozen long-term model (LTM) trained on 909 canonical POP909 melody MIDI files \cite{wang2020}, with pitch and inter-onset interval (IOI) viewpoints, maximum order 12, and 24 timing units per quarter-note beat. IOI measures successive onset spacing. Context $X_h$ contains lead notes in up to eight bars preceding cutoff $h$. Integrated reflection combines the LTM with a short-term model (STM) learning sequentially from context and preceding candidate events. The prediction bridge preserves onset spacing, retains the highest simultaneous pitch, shortens overlaps, and verifies serialized event alignment.

Information content (IC) quantifies event surprise. For retained event $i$, let $\ell_i$ denote its likelihood from the prediction model (pitch and IOI factors conditioned on preceding events) and $\epsilon$ the machine epsilon used by the model. IC in bits is
\begin{equation}
IC_i=-\log_2(\ell_i+\epsilon).
\end{equation}
IDyOMpy also estimates approximate entropy in bits, representing predictive uncertainty. Both per-event measures and their candidate means complement thematic evidence in judgments about continuity and change.

\subsection{Candidate-Centered Evidence Organization}\label{sec:reflection}
Evidence organization is a distinct design dimension from resource availability. Independent access provides thematic and predictive evidence through separate queries for agent coordination. Creative Reflection organizes these complementary perspectives around a shared melodic candidate.

The integrated response connects historical context, candidate comparison, and musical expectation. Given candidate melody $Y$ and historical cutoff $h$ with preceding context $X_h$, the agent may specify a theme family $f$, a reference window $U$ ending before $h$, or both. If $f$ is selected, $U$ belongs to that family and defaults to its latest historical occurrence. Creative Reflection returns structured complementary evidence $\mathcal E$:
\begin{equation}
\mathcal E(Y;h,f,U)=(\mathcal H(f;h),\mathcal C(U,Y),\mathcal I(Y\mid X_h)).
\end{equation}
Here $\mathcal H$ provides family history when applicable and the number of other families; $\mathcal C$ characterizes the relation between reference and candidate; $\mathcal I$ reports IC and approximate entropy. An unspecified family is denoted by $f=\varnothing$; an unresolved reference by $U=\varnothing$, in which case $\mathcal C$ is absent.

Candidate comparison preserves six dimensions: onset agreement, contour, interval, duration and pitch similarities, and event agreement. It reuses the onset and sequence matching measures above, applying SequenceMatcher also to sixteenth-note-quantized durations and MIDI pitches. For event agreement, events comprise pitch, onset, and duration (both times quantized to sixteenth notes), ignoring velocity. The score is twice the multiset overlap divided by the combined event count. Scores are undefined when their denominators are zero. Equal-length ranges also receive per-bar onset and event comparisons. These dimensions inform judgment without a composite quality score.

\subsection{Agent-Directed Creative Workflow}
Agents retain authority over creative decisions, interleaving project inspection, thematic queries, MIDI candidate construction, and reflection. They interpret evidence alongside musical intent and structural checks to retain, revise, or replace candidates. A surprising event may serve an intended climax or motivate revision if it conflicts with the planned development.

Guidance encourages non-mutating evidence queries; their order and editing decisions remain agent-directed. Contributions return to the shared DAW project as editable material for subsequent human creative work.

\section{Experimental Design}
\subsection{Comparative Design and Delegated Tasks}\label{sec:conditions}
The comparative design examines two dimensions of cognitive augmentation: resource availability and evidence organization. Five configurations share execution tools $\mathcal T$ (REAPER MCP, scripting, MIDI and rhythm analyzers) with configuration-specific guidance. B uses execution tools alone; M adds thematic memory with thematic-only reflection; E adds musical expectation with predictive-only reflection. D adds both through independent access; C adds both through integrated Creative Reflection (full TCCA). The comparisons address overall augmentation (B/C), cognitive resource complementarity (single versus dual resources), and evidence organization (D/C).

Three delegated creative tasks are paired within each of three multitrack songs: Completion (filling a gap), Revision (transforming existing material), and Development (extending the lead over a longer region; Table~\ref{tab:setup}). File hashes verify consistency of matched inputs (RPP, lead MIDI, metadata, task prompt) and shared analyzers. Agents use \texttt{gpt-6-sol} at high reasoning effort, working symbolically without audio rendering or feedback. One run per song--task pair per configuration yields 45 outputs (18 original B/C, 27 additional M/E/D).
\begin{table}[!t]
\caption{Inclusive target and historical reference bars for paired tasks. Completion and Development start blank; Revision retains the target melody. Each song--task pair yields one output per configuration.}
\label{tab:setup}
\centering\footnotesize
\begin{tabular}{@{}llcc@{}}
\toprule
Song & Range & Compl./Rev. & Dev. \\
\midrule
City & Target & 45--52 & 29--56 \\
 & Reference & 21--28 & 13--28 \\
Skylight & Target & 97--104 & 73--112 \\
 & Reference & 33--48 & 9--72 \\
NEON TIDE & Target & 53--60 & 49--60 \\
 & Reference & 25--32 & 25--32 \\
\bottomrule
\end{tabular}
\end{table}

\subsection{Multi-Level Evaluation}
Evaluation connects creative processes, musical artifacts, and listener perception \cite{agres2016,lerch2025}. For RQ1, process-level evidence links queries, expressed judgments, and candidate-to-final comparisons. Query counts track attempts to access each evidence channel.

For RQ2, artifact-level thematic metrics quantify reuse and variation independently of agent-discovered families. The evaluator matches eligible one-, two-, and four-bar historical windows (Table~\ref{tab:setup}) to target melodies by pitch and rhythm similarity. It selects qualified nonoverlapping matches. Let $\mathcal N_T$ be the nonempty set of voice-selected target-note IDs, $K$ the selected occurrence count, and $M_k\subseteq\mathcal N_T$ the IDs covered by occurrence $k$ ($1\leq k\leq K$). The thematic coverage (E1) is
\begin{equation}
\mathrm{Cov}=\frac{|\bigcup_{k=1}^{K}M_k|}{|\mathcal N_T|}.
\end{equation}
E1 also counts occurrences per eight bars over the first through last target-note onset bars. E2 reports exact-copy share and variant share (non-exact matches) among matched occurrences when any exist.

Melodic descriptors (E3) measure note density (notes per quarter-note beat) and MIDI pitch range (maximum minus minimum). E4 averages per-note IC and approximate entropy using the shared frozen LTM alone with up to eight preceding bars; integrated reflection uses the combined LTM and STM.

Exploratory temporal descriptors characterize the distribution of surprise across bars. For inclusive target bars $[a,b]$, let $\overline{IC}_j$ be the mean IC of scored notes in bar $j$, and $\mathcal J$ the indices $a\leq j<b$ for which $\overline{IC}_j$ and $\overline{IC}_{j+1}$ are defined. For nonempty $\mathcal J$, mean absolute adjacent-bar change is
\begin{equation}
D_{IC}=\frac{1}{|\mathcal J|}\sum_{j\in\mathcal J}|\overline{IC}_{j+1}-\overline{IC}_j|.
\end{equation}
Other descriptors include the population standard deviation (SD) of bar means and analogous approximate-entropy measures.

Post hoc harmonic descriptors, adapted from \cite{yeh2021harmonization}, assess accompaniment compatibility. Shared half-beat chord estimates use REAPER accompaniment MIDI/audio (excluding lead and percussion), bass-aware templates, and Viterbi decoding. The duration-based chord-tone ratio (DCTR) divides chord-tone overlap duration by eligible overlap duration, clipping positive-duration notes at the target end and counting overlaps separately. The adapted chord-tone to non-chord-tone ratio (CTnCTR) counts chord tones and qualifying non-chord tones among voice-selected onsets in known chords, divided by all such onsets. A non-chord tone qualifies if its immediate successor is chord-eligible and one or two semitones away. Melody--chord tonal distance (MCTD) averages Euclidean distances from note pitch-class vectors to centroids of unique chord pitch-class vectors, weighted by eligible overlap duration. Means exclude unknown/chordless intervals but include eligible portions of partially covered timelines (35/45 outputs); scores are undefined when their denominators are zero.

Comparisons use equal-weight matched-case means; paired B/C thematic and predictive sign-flip tests are exploratory given shared songs. All 45 outputs enter artifact analysis, with compositions preserved after evaluation-input recovery or review of three initial engineering-check issues (two note-overlap cases and one plugin-state serialization discrepancy). Sensitivity analyses omit the two affected pairs across configurations.

\subsection{Listening Study and Statistical Analysis}
Perception-level evaluation (RQ3) compares full TCCA with the execution-capable baseline: 20 listeners each evaluated nine anonymized B/C song--task audio pairs. All listeners provided informed consent and participated voluntarily. Responses were collected anonymously. Excerpts included established themes and target melodies; rendering settings matched across conditions. Listeners separately indicated overall musical and thematic-development preferences (180 forced choices per question). Anonymized A/B labels concealed conditions; C was presented as audio A in three pairs and audio B in six, with positions fixed per pair.

Crossed resampling accounts for listeners and items. Independent resampling of 20 listener rows and nine item columns with replacement (50,000 replicates) yielded approximate 95\% percentile intervals for C choice shares, conditional on the evaluated outputs. A two-sided exact sign test assumed a null probability of $0.5$ that a listener favors C in a majority of the nine fixed pairs, with Holm correction across questions. Listener sensitivity analyses also omitted each song in turn.

\section{Results}
\subsection{Cognitive Evidence in Creative Decisions (RQ1)}
\begin{figure}[!t]
\centering
\includegraphics[width=\columnwidth]{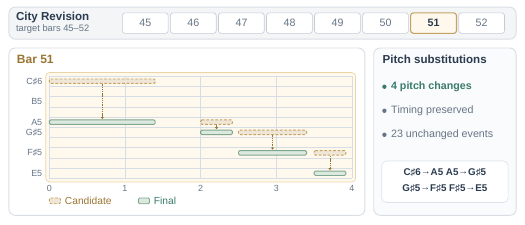}
\caption{Reflection-informed revision in City (bar 51). Candidate pitches (C$\sharp$6, A5, G$\sharp$5, F$\sharp$5) become (A5, G$\sharp$5, F$\sharp$5, E5) with unchanged timing, verified against trace and final-event records.}
\label{fig:case}
\end{figure}

The City Revision case illustrates how cognitive evidence informs agent-directed creative judgment. The agent retrieved earlier themes (including bars 37--40) and planned to retain the main climax at bars 47--48. A candidate introduced a second peak (C$\sharp$6) at bar 51, with an IC of 13.629 bits (combined LTM and STM). Interpreting the returned evidence in light of its intended climax, the agent described the peak as abrupt and chose an A5 response; pitch selection remained agent-directed. Independent final-event records confirmed four pitch substitutions at bar 51 with unchanged timing; the remaining 23 candidate events were unchanged (Fig.~\ref{fig:case}). C received 15/20 overall and 17/20 thematic-development preference choices.

Cross-case traces document both candidate retention and revision under reflection. All nine C runs returned integrated reflection results; query attempts covered both evidence channels in nine C and eight D cases. Candidate-to-final matching used pitch, onset, and duration (quarter-note timing rounded to five decimal places). Among six C reflection outputs with complete event records, three candidates retained all events and three underwent further editing.

\subsection{Complementary Cognitive Resources (RQ2)}
Both dual-resource configurations exhibited higher mean thematic coverage (D: 72.44\%, C: 67.19\%) than B, M, or E (Table~\ref{tab:metrics}). C exceeded M and E in six of nine matched pairs each, by 7.11 and 5.66 percentage points on average. E exhibited the highest variant share (77.15\%), distinguishing the extent of thematic reuse from the proportion of transformed matched instances.
\begin{table}[!t]
\caption{Musical characteristics across cognitive configurations (equal-weight means of nine matched song--task pairs per configuration). Temporal and harmonic descriptors are exploratory; harmonic means use eligible chord intervals.}
\label{tab:metrics}
\centering\footnotesize
\begin{tabular}{@{}lrrrrr@{}}
\toprule
Metric & B & M & E & D & C\\
\midrule
Coverage (\%) & 61.10 & 60.09 & 61.54 & 72.44 & 67.19\\
Variant share (\%) & 66.48 & 68.39 & 77.15 & 63.78 & 70.81\\
Mean IC (bits) & 6.671 & 6.875 & 6.566 & 6.680 & 6.637\\
$D_{IC}$ (bits) & 1.938 & 1.738 & 1.570 & 1.909 & 1.523\\
\midrule
DCTR (\%) & 57.26 & 58.02 & 57.52 & 57.46 & 58.36\\
CTnCTR (\%) & 76.72 & 74.61 & 76.00 & 78.15 & 78.53\\
MCTD & 1.443 & 1.441 & 1.438 & 1.437 & 1.431\\
\bottomrule
\end{tabular}
\end{table}

Thematic return and transformation coexisted in C. Relative to B, C exhibited higher mean coverage (+6.09 percentage points) and variant share (+4.33 points) (exploratory paired sign-flip $p=.328$ and $.766$). In Skylight Completion, C combined a 13-note exact return (bars 33--36 to 97--100) with rhythmic and mixed variants at bars 101--103. Coverage was 50.0\% in B and 77.8\% in C; 19/20 listeners preferred C on each question.

\subsection{Organization of Cognitive Evidence (RQ2)}
Independent access and integrated reflection exhibited distinct musical profiles with both cognitive resources available. D achieved the greatest coverage. Relative to D, C exhibited a 7.03-percentage-point higher variant share, with higher means across all three task types. C combined substantial coverage with the smallest mean absolute adjacent-bar IC change (1.523 bits), 20.2\% below D. Their mean IC values were similar (C: 6.637; D: 6.680 bits).

Relative to B, C exhibited a 21.4\% reduction in adjacent-bar IC change, with lower values in seven of nine pairs (nominal sign-flip $p=.0156$; Holm-adjusted $p=.0625$ across four exploratory temporal descriptors). In the original B/C note-level analysis, variants had higher mean IC than exact copies in seven of eight eligible C cases and four of six B cases, illustrating that thematic relationships can coexist with statistical surprise.

For harmonic compatibility, C had the highest mean DCTR and CTnCTR and lowest MCTD within eligible chord contexts. C and D had similar mean execution times (328.3 and 327.6 seconds).

Key contrasts persisted in the seven-pair sensitivity analysis: D and C retained their coverage advantage over B, M, and E; C retained higher variant share and smaller adjacent-bar IC change than D. E had the smallest adjacent-bar change in that subset.

\subsection{Listener Preference (RQ3)}
Listeners preferred full TCCA over the execution-capable baseline in blind comparisons. C received 130/180 choices for overall preference (72.2\%) and 138/180 for thematic development (76.7\%). Both crossed-bootstrap intervals lay above 50\% (Table~\ref{tab:listener}). All 20 listeners favored C in a majority of the nine items on each question (Holm-adjusted sign-test $p=3.81\times10^{-6}$ each). C received item-level majorities in eight overall comparisons (one tie) and seven thematic-development comparisons. Revision had the highest thematic-development preference for C (86.7\%).

\emph{Sensitivity analyses:} Omitting Skylight Development yielded C preference shares of 115/160 (71.9\%) overall and 129/160 (80.6\%) for thematic development. Leave-one-song-out preference shares were 71.7--72.5\% overall and 75.0--78.3\% for thematic development.
\begin{table}[!t]
\caption{Preference for full TCCA (C) over B by task and evaluation unit. Aggregate intervals use the crossed listener--item bootstrap. W/T/L denotes item-level majority wins, ties, and losses.}
\label{tab:listener}
\centering\footnotesize
\begin{tabular}{@{}lcc@{}}
\toprule
Task / summary & Overall & Thematic dev.\\
\midrule
Completion & 44/60 (73.3\%) & 45/60 (75.0\%)\\
Revision & 40/60 (66.7\%) & 52/60 (86.7\%)\\
Development & 46/60 (76.7\%) & 41/60 (68.3\%)\\
\midrule
All choices & \textbf{130/180 (72.2\%)} & \textbf{138/180 (76.7\%)}\\
95\% interval & [60.6, 83.3]\% & [61.1, 88.9]\%\\
Listener majority & 20/20 & 20/20\\
Item W/T/L & 8/1/0 & 7/0/2\\
\bottomrule
\end{tabular}
\end{table}

\section{Discussion}
\emph{Complementary cognitive resources.} Cognitive augmentation can be designed around complementary perspectives on a creative problem. The dual-resource coverage advantage supports the combination of thematic identity and contextual predictability in melody development. The high variant share in E and high coverage in D distinguish transformation from the extent of thematic reuse. These patterns motivate selecting resources according to their cognitive roles: thematic memory grounds judgments in established musical ideas, while musical expectation characterizes the unfolding events. Together, they support decisions about continuity and change.

\emph{Evidence organization as a design dimension.} The organization of cognitive evidence matters alongside the selection of resources. D and C exhibit distinct musical profiles with both resources available. Their similar mean IC and different adjacent-bar IC changes distinguish overall surprise from its temporal organization. Independent access leaves the coordination of separate queries to the agent. Integrated reflection associates thematic history and contextual expectation with a common object of judgment: the melodic candidate. This organization supports the joint interpretation of thematic identity, transformation, and event predictability while retaining the meaning of each dimension. The D/C comparison motivates candidate-centered organization as an architectural design choice.

\emph{Cognitive support for agent autonomy.} Cognitive augmentation enriches the evidence available for agent-directed decisions. In City Revision, the agent interpreted an unexpected event in relation to its intended climax, illustrating how musical intent gives predictive evidence its creative significance. This perception-informed reflection \cite{agres2016} supports motif development \cite{bhandari2025} through evidence rather than candidate-acceptance gates \cite{xu2026}. Listener preferences for C over B support the musical value of full TCCA. Differences across preference dimensions highlight the multidimensional character of musical evaluation.

\emph{Cognitive augmentation in cooperative creative work.} Shared musical context connects delegated judgment to the evolving creative artifact. Thematic memory grounds agent contributions in established ideas. Bounded delegation defines the goal and editable region; cognitive evidence supports autonomous judgment. Native editable outputs let human collaborators review, revise, and develop contributions, sustaining cooperative work through the shared DAW project.

\emph{Scope.} Evaluation covers nine song--task pairs across three songs, with configuration-specific guidance. Repeated generations across more songs would characterize variability.

\section{Conclusion}
Mnemotif introduces theme-centric cognitive augmentation for agent-directed melody development within shared DAW projects. Complementary cognitive resources and candidate-centered evidence organization augment execution while preserving agent autonomy. Across five configurations, dual-resource access exhibited higher thematic coverage, and independent access and integrated reflection exhibited distinct musical profiles. Agent traces illustrate evidence-informed revision; in blind B/C comparisons, listeners favored full TCCA in 72.2\% of overall and 76.7\% of thematic-development choices. These findings support resource complementarity and evidence organization as design principles for delegated human--agent creative work.

\bibliographystyle{IEEEtran}
\bibliography{references}

\begin{thebibliography}{10}
\providecommand{\url}[1]{#1}
\csname url@samestyle\endcsname
\providecommand{\newblock}{\relax}
\providecommand{\bibinfo}[2]{#2}
\providecommand{\BIBentrySTDinterwordspacing}{\spaceskip=0pt\relax}
\providecommand{\BIBentryALTinterwordstretchfactor}{4}
\providecommand{\BIBentryALTinterwordspacing}{\spaceskip=\fontdimen2\font plus
\BIBentryALTinterwordstretchfactor\fontdimen3\font minus
  \fontdimen4\font\relax}
\providecommand{\BIBforeignlanguage}[2]{{%
\expandafter\ifx\csname l@#1\endcsname\relax
\typeout{** WARNING: IEEEtran.bst: No hyphenation pattern has been}%
\typeout{** loaded for the language `#1'. Using the pattern for}%
\typeout{** the default language instead.}%
\else
\language=\csname l@#1\endcsname
\fi
#2}}
\providecommand{\BIBdecl}{\relax}
\BIBdecl

\bibitem{yu2023}
\BIBentryALTinterwordspacing
D.~Yu, K.~Song, P.~Lu, T.~He, X.~Tan, W.~Ye, S.~Zhang, and J.~Bian,
  ``{MusicAgent: An AI Agent for Music Understanding and Generation with Large
  Language Models},'' in \emph{Proc. EMNLP: System Demonstrations}, 2023, pp.
  246--255. [Online]. Available:
  \url{https://aclanthology.org/2023.emnlp-demo.21/}
\BIBentrySTDinterwordspacing

\bibitem{elkins2025}
\BIBentryALTinterwordspacing
A.~C. Elkins, S.~Singh, A.~Kieback, S.~Blankenship, U.~P. Amadasun, and
  A.~Chadha, ``{DAWZY: A New Addition to AI Powered "Human in the Loop" Music
  Co-creation},'' in \emph{NeurIPS Workshop on AI for Music}, 2025. [Online].
  Available: \url{https://arxiv.org/abs/2512.03289}
\BIBentrySTDinterwordspacing

\bibitem{doh2026}
\BIBentryALTinterwordspacing
S.~Doh, J.~Koo, M.~Martínez-Ramírez, W.~Choi, W.~Liao, Q.~Wu, J.~Nam, and
  Y.~Mitsufuji, ``{LLM2Fx-Tools: Tool Calling for Music Post-Production},'' in
  \emph{ICLR}, 2026. [Online]. Available:
  \url{https://openreview.net/forum?id=OyIJvyyB3R}
\BIBentrySTDinterwordspacing

\bibitem{hu2026atelier}
Z.~Hu, Y.~Liu, Z.~Zhang, S.~Fontaine, and G.~Chen, ``{Music Atelier: Exploring
  the Knowing--Doing Gap in LLM Creativity via Symbolic Music Composition},''
  in \emph{Proc. IJCAI}, 2026, pp. 5513--5521, doi:
  \url{10.24963/ijcai.2026/614}.

\bibitem{rohrmeier2022}
M.~Rohrmeier, ``{On Creativity, Music's AI Completeness, and Four Challenges
  for Artificial Musical Creativity},'' \emph{Transactions of the International
  Society for Music Information Retrieval}, vol.~5, no.~1, 2022, doi:
  \url{10.5334/tismir.104}.

\bibitem{dai2024}
S.~Dai, H.~Zhang, and R.~B. Dannenberg, ``{The Interconnections of Music
  Structure, Harmony, Melody, Rhythm, and Predictivity},'' \emph{Music \&
  Science}, vol.~7, 2024, doi: \url{10.1177/20592043241234758}.

\bibitem{bhandari2025}
K.~Bhandari, G.~A. Wiggins, and S.~Colton, ``{Yin-Yang: Developing Motifs With
  Long-Term Structure And Controllability},'' in \emph{Proc. EvoMUSART}, ser.
  Lecture Notes in Computer Science, vol. 15611, 2025, pp. 1--17, doi:
  \url{10.1007/978-3-031-90167-6_1}.

\bibitem{he2025}
Q.~He, Z.~Wang, and G.~Xia, ``{TOMI: Transforming and Organizing Music Ideas
  for Multi-Track Compositions with Full-Song Structure},'' in \emph{Proc.
  ISMIR}, 2025, pp. 337--345, doi: \url{10.5281/zenodo.17811376}.

\bibitem{pearce2012}
M.~T. Pearce and G.~A. Wiggins, ``{Auditory Expectation: The Information
  Dynamics of Music Perception and Cognition},'' \emph{Topics in Cognitive
  Science}, vol.~4, no.~4, pp. 625--652, 2012, doi:
  \url{10.1111/j.1756-8765.2012.01214.x}.

\bibitem{pearce2018}
M.~T. Pearce, ``{Statistical Learning and Probabilistic Prediction in Music
  Cognition: Mechanisms of Stylistic Enculturation},'' \emph{Annals of the New
  York Academy of Sciences}, vol. 1423, pp. 378--395, 2018, doi:
  \url{10.1111/nyas.13654}.

\bibitem{ebouky2025}
\BIBentryALTinterwordspacing
B.~W. Ebouky Doualla~Dina, A.~Bartezzaghi, and M.~Rigotti, ``{Eliciting
  Reasoning in Language Models with Cognitive Tools},'' in \emph{Advances in
  Neural Information Processing Systems}, vol.~38, 2025. [Online]. Available:
  \url{https://proceedings.neurips.cc/paper_files/paper/2025/hash/3b911f3e7fc3586e5a5fff70c0da5b72-Abstract-Conference.html}
\BIBentrySTDinterwordspacing

\bibitem{pearce2007}
\BIBentryALTinterwordspacing
M.~T. Pearce and G.~A. Wiggins, ``{Evaluating Cognitive Models of Musical
  Composition},'' in \emph{Proc. 4th Int. Joint Workshop on Computational
  Creativity}, 2007, pp. 73--80. [Online]. Available:
  \url{https://www.marcus-pearce.com/assets/papers/PearceWigginsCC07.pdf}
\BIBentrySTDinterwordspacing

\bibitem{agres2016}
K.~Agres, J.~Forth, and G.~A. Wiggins, ``{Evaluation of Musical Creativity and
  Musical Metacreation Systems},'' \emph{Computers in Entertainment}, vol.~14,
  no.~3, pp. 3:1--3:33, 2016, doi: \url{10.1145/2967506}.

\bibitem{reaper}
{Cockos Incorporated}, ``{REAPER},'' Computer software, [Online]. Available:
  \url{https://www.reaper.fm/}.

\bibitem{yuan2024}
\BIBentryALTinterwordspacing
R.~Yuan, H.~Lin, Y.~Wang, Z.~Tian, S.~Wu, T.~Shen, G.~Zhang, Y.~Wu, C.~Liu,
  Z.~Zhou, L.~Xue, Z.~Ma, Q.~Liu, T.~Zheng, Y.~Li, Y.~Ma, Y.~Liang, X.~Chi,
  R.~Liu, Z.~Wang, C.~Lin, Q.~Liu, T.~Jiang, W.~Huang, W.~Chen, J.~Fu,
  E.~Benetos, G.~Xia, R.~Dannenberg, W.~Xue, S.~Kang, and Y.~Guo,
  ``{ChatMusician: Understanding and Generating Music Intrinsically with
  LLM},'' in \emph{Findings of ACL}, 2024, pp. 6252--6271. [Online]. Available:
  \url{https://aclanthology.org/2024.findings-acl.373/}
\BIBentrySTDinterwordspacing

\bibitem{xu2026}
\BIBentryALTinterwordspacing
Y.~Xu, ``{Libretto: Giving LLM Agents a Sense of Musical Structure},''
  \emph{arXiv preprint arXiv:2606.22708}, 2026. [Online]. Available:
  \url{https://arxiv.org/abs/2606.22708}
\BIBentrySTDinterwordspacing

\bibitem{shih2022}
Y.-J. Shih, S.-L. Wu, F.~Zalkow, M.~Müller, and Y.-H. Yang, ``{Theme
  Transformer: Symbolic Music Generation with Theme-Conditioned Transformer},''
  \emph{IEEE Transactions on Multimedia}, vol.~25, pp. 3495--3508, 2023, doi:
  \url{10.1109/TMM.2022.3161851}.

\bibitem{meredith2002}
D.~Meredith, K.~Lemström, and G.~A. Wiggins, ``{Algorithms for Discovering
  Repeated Patterns in Multidimensional Representations of Polyphonic Music},''
  \emph{Journal of New Music Research}, vol.~31, no.~4, pp. 321--345, 2002,
  doi: \url{10.1076/jnmr.31.4.321.14162}.

\bibitem{conklin1995}
D.~Conklin and I.~H. Witten, ``{Multiple Viewpoint Systems for Music
  Prediction},'' \emph{Journal of New Music Research}, vol.~24, no.~1, pp.
  51--73, 1995, doi: \url{10.1080/09298219508570672}.

\bibitem{hansen2014}
N.~C. Hansen and M.~T. Pearce, ``{Predictive Uncertainty in Auditory Sequence
  Processing},'' \emph{Frontiers in Psychology}, vol.~5, p. 1052, 2014, doi:
  \url{10.3389/fpsyg.2014.01052}.

\bibitem{gold2019}
B.~P. Gold, M.~T. Pearce, E.~Mas-Herrero, A.~Dagher, and R.~J. Zatorre,
  ``{Predictability and Uncertainty in the Pleasure of Music: A Reward for
  Learning?}'' \emph{Journal of Neuroscience}, vol.~39, no.~47, pp. 9397--9409,
  2019, doi: \url{10.1523/JNEUROSCI.0428-19.2019}.

\bibitem{cheung2019}
V.~K.~M. Cheung, P.~M.~C. Harrison, L.~Meyer, M.~T. Pearce, J.-D. Haynes, and
  S.~Koelsch, ``{Uncertainty and Surprise Jointly Predict Musical Pleasure and
  Amygdala, Hippocampus, and Auditory Cortex Activity},'' \emph{Current
  Biology}, vol.~29, no.~23, pp. 4084--4092.e4, 2019, doi:
  \url{10.1016/j.cub.2019.09.067}.

\bibitem{pearce2010group}
M.~T. Pearce, D.~Müllensiefen, and G.~A. Wiggins, ``{Melodic Grouping in Music
  Information Retrieval: New Methods and Applications},'' in \emph{Advances in
  Music Information Retrieval}, ser. Studies in Computational
  Intelligence.\hskip 1em plus 0.5em minus 0.4em\relax Springer, 2010, vol.
  274, pp. 364--388, doi: \url{10.1007/978-3-642-11674-2_16}.

\bibitem{tsai2024}
C.-G. Tsai, ``{Predictive Processing within Music Form: Analysis of Uncertainty
  and Surprise in Different Sections of Sonata Form},'' \emph{Music \&
  Science}, vol.~7, 2024, doi: \url{10.1177/20592043241267076}.

\bibitem{marion2025}
G.~Marion, F.~Gao, B.~P. Gold, G.~M. Di~Liberto, and S.~Shamma, ``{IDyOMpy: A
  New Python-Based Model for the Statistical Analysis of Musical
  Expectations},'' \emph{Journal of Neuroscience Methods}, vol. 415, p. 110347,
  2025, doi: \url{10.1016/j.jneumeth.2024.110347}.

\bibitem{wang2020}
Z.~Wang, K.~Chen, J.~Jiang, Y.~Zhang, M.~Xu, S.~Dai, and G.~Xia, ``{POP909: A
  Pop-song Dataset for Music Arrangement Generation},'' in \emph{Proc. ISMIR},
  2020, pp. 38--45, doi: \url{10.5281/zenodo.4245366}.

\bibitem{lerch2025}
A.~Lerch, C.~Arthur, N.~Bryan-Kinns, C.~Ford, Q.~Sun, and A.~Vinay, ``{Survey
  on the Evaluation of Generative Models in Music},'' \emph{ACM Computing
  Surveys}, vol.~58, no.~4, pp. 99:1--99:36, 2026, doi: \url{10.1145/3769106}.

\bibitem{yeh2021harmonization}
Y.-C. Yeh, W.-Y. Hsiao, S.~Fukayama, T.~Kitahara, B.~Genchel, H.-M. Liu, H.-W.
  Dong, Y.~Chen, T.~Leong, and Y.-H. Yang, ``Automatic melody harmonization
  with triad chords: A comparative study,'' \emph{Journal of New Music
  Research}, vol.~50, no.~1, pp. 37--51, 2021, doi:
  \url{10.1080/09298215.2021.1873392}.

\end{thebibliography}
\end{document}